\pdfoutput=1
\documentclass[journal,article,submit,moreauthors]{mdpi}

\firstpage{1} 
\pubvolume{1}
\issuenum{1}
\articlenumber{0}
\pubyear{2026}
\copyrightyear{2026}
\datereceived{ } 
\daterevised{ } % Comment out if no revised date
\dateaccepted{ } 
\datepublished{ } 
\usepackage{mathtools}
\usepackage{tikz-cd}
\usepackage{amsmath}
\usepackage{amssymb}
\usepackage{mathrsfs}
\usepackage{etex}
\usepackage{mathtools}
\usepackage{amssymb}
\usetikzlibrary{arrows.meta}
\allowdisplaybreaks[2]
\newcommand{\C}{\mathbb C}\newcommand{\Z}{\mathbb Z}\newcommand{\R}{\mathbb R}
\newcommand{\cat}[1]{\text{\textbf{#1}}}
\newcommand{\ket}[1]{|#1\rangle}\newcommand{\bra}[1]{\langle#1|}
\DeclareMathOperator{\Tor}{Tor}\DeclareMathOperator{\coker}{coker}\DeclareMathOperator{\End}{End}\DeclareMathOperator{\Hom}{Hom}\DeclareMathOperator{\Tr}{Tr}\DeclareMathOperator{\Aut}{Aut}\DeclareMathOperator{\Pic}{Pic}

\Title{Morita Equivalence and Quantum Complementarity in M2-Branes}

\Author{Fabián Caro-Pérez \textsuperscript{1,2}, María Pilar García del Moral \textsuperscript{3} and Álvaro Restuccia \textsuperscript{1}}
\AuthorNames{Fabián Caro-Pérez, María Pilar García del Moral and Álvaro Restuccia}

\address{%
\textsuperscript{1} \quad Departamento de Física, Universidad de Antofagasta, Campus Coloso, Aptdo 02800, Antofagasta, Chile\\
\textsuperscript{2} \quad Departamento de Física y Astronomía, Universidad Andrés Bello, Av. República 252, Santiago, Chile\\
\textsuperscript{3} \quad Área de Física, Departamento de Química e Instituto de Computación Científica (SCRIUR), Universidad de La Rioja, C/ Madre de Dios 53, Logroño 26006, La Rioja, España}

\abstract{A perfect finite pairing associated with a level-restricted
torsion in compactified M2-branes determines a marked
Weyl--Heisenberg $*$-algebra. We establish its isomorphism
with the Weyl algebra of the MUF formalism and construct
explicit invertible Morita bimodules. The correspondence
preserves correlators and quantum complementarity, yielding
arithmetic constraints on MUB and real SIC fiducials.
Tannakian reconstruction recovers the finite central
extension and its tensor structure. Subgroup projection
modifies holonomy observables and quantum overlaps while
preserving ordinary Morita equivalence. We further obtain
a sufficient criterion for torsion-induced spectral
multiplicities in a physical realization of the reduced
algebra.}

\begin{document}

\section{Introduction}
The identification of physical realisations of non-commuting operators that exhibit quantum complementarity is an important step towards understanding their potential applications in quantum information storage. Extended objects may exhibit generalised symmetries  with operators beyond those associated with point-like particles, giving rise to additional quantum observables. Such structures may encode additional information. From this perspective, M-theory, String theory and Supergravity provide interesting theoretical frameworks in which to investigate the interplay between generalised symmetries and quantum complementarity. Moreover, these frameworks may also offer useful insights in other contexts, such as quantum field theories (QFTs) or condensed matter systems. Thus, exploring the interplay between generalised symmetries and quantum information may provide a fruitful avenue for further research.
\newline

\noindent
Generalized global symmetries extend the conventional notion of symmetry by incorporating topological operators
acting on extended charged objects \cite{GKSW}, \cite{Schafer-Nameki:2023jdn}.  In this paper we study these symmetries and its interplay with quantum complementarity in the context of M2-branes. We consider a class of compact M2-branes formulated on $M_9\times T^2$. The global symmetries and the gauging process are related to the torsion classes associated with parabolic monodromy of a Euclidean worldvolume $\Sigma_3$ and the coupling to a BF-type term.

\noindent
It is a nontrivial $U(1)$ fibration associated with
a \textit{twisted--torus bundle} \cite{M2}. The shift and winding symmetries of the theory,
originally associated with continuous $U(1)$
symmetries, are reduced to discrete subgroups through
the background gauge structures and quantization
conditions arising in the anomaly-free formulation
of the M2-brane \cite{M2}. The torsional sector is then characterized by discrete holonomies and nontrivial exchange phases between the corresponding topological operators.
\newline

\noindent
In quantum information, finite shift and clock operators describe quantum complementarity \cite{Schwinger}, \cite{WF}. Mutually unbiased frames (MUF) generalize mutually unbiased bases (MUB) to normalized linearly independent families, including nonorthogonal circulant frames \cite{MUF}.

\begin{figure}
    \centering
    \includegraphics[width=0.8\linewidth]{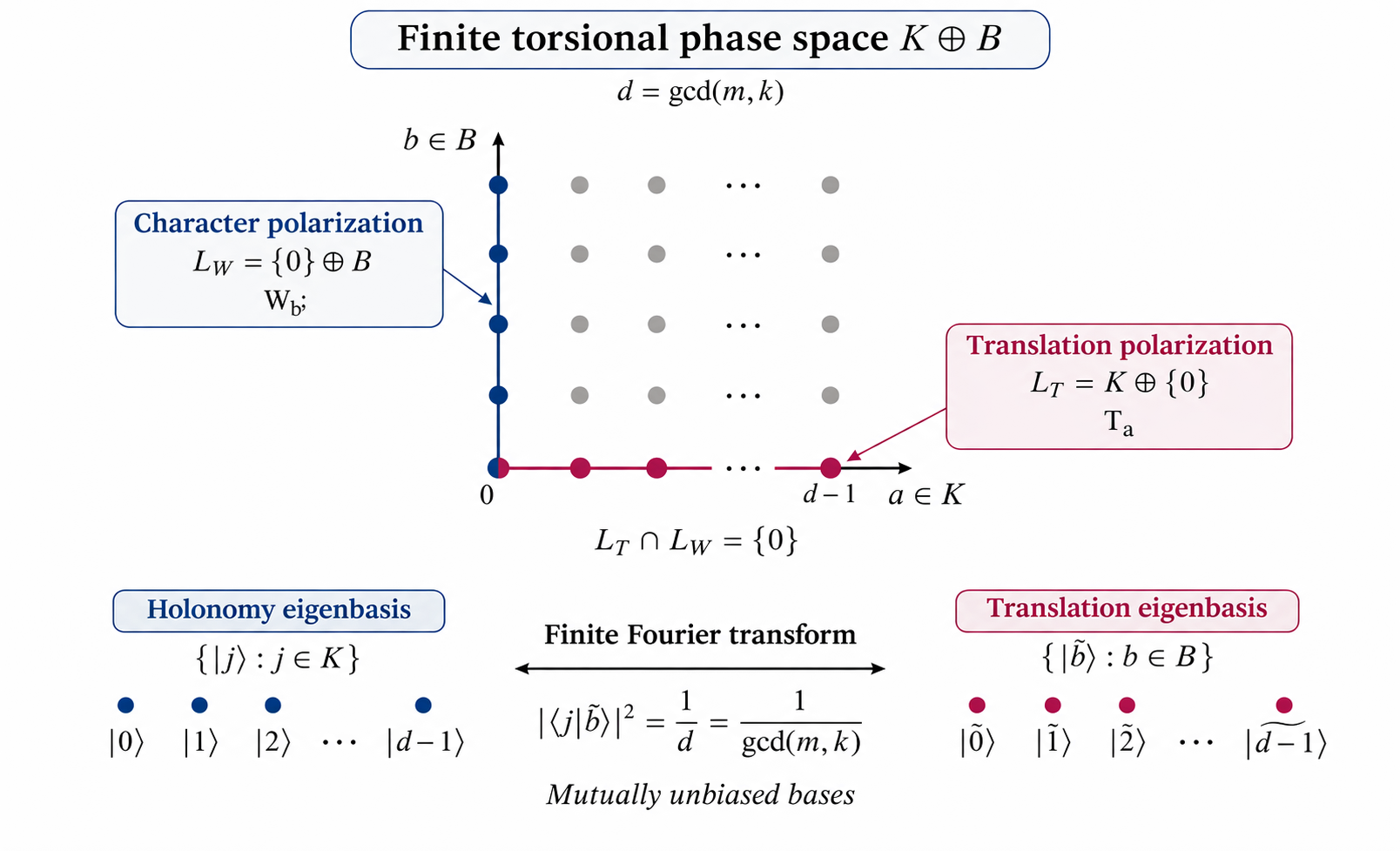}
    \caption{Complementary polarizations of the finite M2-brane torsional
phase space $K\oplus B$ and their associated mutually unbiased
bases, related by the discrete Fourier transform.}
    \label{figure1}
\end{figure}

\noindent
In this sense, we can establish a Morita equivalence between the torsion algebra of a class of M2-branes and the Weyl--Heisenberg algebra for MUB and MUF constructions. Indeed, we can explicitly prove the existence of a $*$-isomorphism between the finite-dimensional algebra of torsion operators generated by torsional translations and character operators of the reduced M2-brane sector and the Weyl algebra obtained in \cite{MUF}. Such a $*$-isomorphism identifies translations and character operators while preserving the exchange phase, the trace and normalised correlators in the appropriate Hilbert space. This structure can be correlated with polarizations in the sense that the torsional translation and character families correspond to maximal isotropic (Lagrangian) subgroups $L$ \cite{FMS}, see the figure \ref{figure1} in section~\ref{section:The reduced torsion pairing of the M2-brane}.

\noindent
The mutually transverse polarizations allow the MUB to be obtained, as described in \cite{McNulty:2024ggu}. Meanwhile, the circulant construction allows the MUF, \cite{MUF}, to be obtained within the same representation of the Weyl–Heisenberg algebra. This marked $*$-isomorphism connects the two constructions at the operator level and induces the corresponding Morita equivalence.

\noindent
Related Heisenberg algebras arise through the linking pairing of noncommuting torsion-flux operators \cite{FMS}, \cite{FMSunc}. Torsion pairings also enter SymTFT constructions from M-theory compactifications \cite{Apruzzi:2021nmk}.

\noindent
While ordinary Morita equivalence \cite{Morita}
preserves the module category independently of the torsional dimension, the full tensor category of representations, together with its fiber functor, allows us to reconstruct the finite Heisenberg group \cite{EGNO}, \cite{DM}. Motivated by \cite{M2}, we focus on
the finite torsional sector of the compactified M2-brane, determined by the compatibility between the parabolic monodromy of the worldvolume and the discrete level $k$ of the inflow term\footnote{The
\textit{mapping torus} is a Euclidean worldvolume in this construction}.

%%%%%%%%%%%%%%%%%%%%%%%%%%%%%%%%%%%%%%
\section{Supermembrane context}
\label{sec:supermembrane}

\noindent
Consider the bosonic sector of the M2-brane compactified on
$M_9\times T^2$, with embedding maps
$X:\Sigma_3\longrightarrow M_9\times T^2$, where $\Sigma_3$ denotes
its three-dimensional worldvolume.

\noindent
Before introducing the background fields, the
compact sector of the M2-brane exhibits the global
symmetries \cite{M2}
\begin{align}
 \mathbb{G}^{(1)}\cong\bigoplus_{r=1}^{2}
 \left(U(1)^{(1)}_{w,r}\oplus U(1)^{(0)}_{m,r}\right),
\end{align}
associated with the winding and monopole symmetries,
respectively. In the absence of the Wess--Zumino
coupling, the anomaly-free Polyakov-type action, in the conventions
of \cite{M2}, is given by
\begin{align}\label{ECUACION: ACTION FREE ANOMALY}
S_T(g,X^r,X^\mu,\mathcal{B}^r, \widetilde{\mathcal{B}}^r)={}&-\frac{1}{2}\int_{\Sigma_3}\bigg(DX^r\wedge \star DX_r-dX^r\wedge \widetilde{\mathcal{B}}_r\bigg)+\frac{k}{2}\int_{\mathcal{D}}\mathcal{B}^r\wedge d \widetilde{\mathcal{B}}_r
\notag
\\
&+S_{nc}(g,X^\mu)+\tilde{S}(g).
\end{align}
Here, $S_{nc}(g,X^\mu)$ describes the noncompact sector and $\tilde{S}(g)$
is the worldvolume metric term. The Hodge dual is defined with respect
to the worldvolume metric $g$. The background connections
$\mathcal{B}^r$ and $\widetilde{\mathcal{B}}^r$ are locally one- and
two-forms, respectively, with $DX^r=dX^r-k\mathcal{B}^r$.
The BF-type inflow term, defined on the auxiliary four-dimensional
manifold $\mathcal{D}$ with $\partial\mathcal{D}=\Sigma_3$, cancels
the mixed 't~Hooft anomaly associated with the simultaneous gauging
of the monopole and winding symmetries.
\vspace{3mm}

\noindent
We distinguish the embedding maps $X^\mu$ into
the noncompact sector from the compact maps $X^r$,
with $r=1,2$. The latter define angular variables
whose winding information is encoded in the
periods of $dX^r$. For flat background connections,
the equations of motion and Bianchi identities imply the closure
of the corresponding current forms, up to normalization,
\begin{align}
 J_m^r&=\star DX^r, \quad
 J_w^r=DX^r,
 \notag
\end{align}
which determine the monopole and winding sectors,
respectively, of the generalized symmetries
of the M2-brane \cite{GKSW}, \cite{M2}. Their corresponding topological operators are
\begin{align}\label{eq:2}
 U_\alpha^r(\mathcal N_2)
 ={}&\exp\left(i\alpha
 \int_{\mathcal N_2}J_m^r\right),\quad
 U_\beta^r(\mathcal Q_1)
 =\exp\left(i\beta
 \int_{\mathcal Q_1}J_w^r\right),
\end{align}
where $\alpha$ and $\beta$ are the corresponding
symmetry parameters, and $\mathcal N_2$ and
$\mathcal Q_1$ are closed surfaces and lines in
$\Sigma_3$, respectively. Their supports correspond
to the $0$-form and $1$-form symmetry sectors.

\noindent
For each compact direction,
suppressing the index $r$, the corresponding
Ward identity in the path integral leads to
the exchange relation \cite{M2}
\begin{align}\label{ward}
 \langle U_\alpha(\mathcal N_2)U_\beta(\mathcal Q_1)\rangle
 \cong{}&
 \exp\left(i\frac{n_{\alpha}n_{\beta}}{k}
 I(\mathcal N_2,\mathcal Q_1)\right)\times
 \langle U_\beta(\mathcal Q_1)U_\alpha(\mathcal N_2)\rangle,
\end{align}
where $n_\alpha,n_\beta\in\Z$
denote the integer charge labels and
$I(\mathcal N_2,\mathcal Q_1)$ is the intersection
number between the corresponding surface and line. As anticipated in \cite{M2}, torsion effects can be studied through the linking pairing. In the following sections, we investigate this mechanism for a worldvolume with parabolic monodromy and its  compatibility with the discrete level $k$.

\noindent
The global description of the background fields in terms of line bundles $\mathcal{L}$ and $1$-gerbes introduces topological information not captured by their local curvatures alone. In the flat sector, $DX^r=0$ gives a parallel trivialization of $\mathcal L^{\otimes k}$, so the holonomies of $\mathcal L$ lie in $\mu_k$,
\begin{align}
 \mu_k=\left\{z\in U(1):z^k=1\right\}
 \cong\mathbb Z_k.
 \notag
\end{align}
Although the local covariant currents vanish in this restricted sector,
nontrivial flat holonomies may still distinguish global configurations.
We now incorporate the global geometry of the Euclidean worldvolume $\Sigma_3$ by
considering it as a twisted torus bundle $T^2\hookrightarrow\Sigma_3\longrightarrow S^1$,
whose monodromy acts on the integral homology of the torus through the parabolic subgroup of 
$SL(2,\mathbb Z)$ \cite{M2}. For the parabolic monodromy
$\mathbb{A}_m$ with $m>0$, the group of coinvariants contains a torsion
summand $\Z_m$, nontrivial for $m>1$. The compatibility between this
torsion and the level-$k$ holonomy restriction selects a finite sector
of order $d=\gcd(m,k)$, as shown in the following section.

\noindent
The resulting torsion pairing provides the exchange phases of the reduced operator algebra \cite{FMS}, \cite{FMSunc}, motivating the identification of
torsional translations and character operators with the shift and clock operators of the Weyl--Heisenberg algebra. This correspondence allows us to investigate quantum complementarity in the reduced membrane sector through mutually unbiased bases and frames \cite{WF},\cite{MUF}, and to determine which global information associated with the monodromy of the worldvolume, the winding and monopole charges, and the level $k$ of the $\mathcal B^r$ coupling is preserved under algebraic and categorical equivalences.
%%%%%%%%%%%%%%%%%%%%%%%%%%%%%%%%%%%%%%%%%%%%%%%
\section{The reduced torsion pairing of the M2-brane}\label{section:The reduced torsion pairing of the M2-brane}
We consider the Euclidean worldvolume $\Sigma_3=E_m$ to be the $T^2$ bundle over $S^1$ with parabolic monodromy,
\begin{align}
 E_m&=(T^2\times[0,1])\big/((x,1)\sim(\mathbb{A}_mx,0)),\notag\\
 \mathbb{A}_m&=\begin{pmatrix}1&m\\0&1\end{pmatrix},~~m>0,\quad 
 (\mathbb{A}_m-I)(u,v)=(mv,0).
\end{align}
The homology sequence of the mapping torus \cite{Hatcher} gives a split exact sequence with quotient $\Z$,
\begin{align}
0&\longrightarrow\coker(\mathbb{A}_m-I)\longrightarrow H_1(E_m;\Z)\longrightarrow\Z\to0.
\end{align}
We denote by
$T=\Tor H_1(E_m;\Z)\cong\Z_m$
the torsion subgroup induced by the parabolic monodromy. The discrete level $k>0$ of the coupling to the TQFT is independent of $m$ and restricts the allowed torsion classes of the line bundles carrying $\mathcal B^r$.
For fixed $r$, consider a flat connection $\mathcal B^r$ on a line bundle $\mathcal L$ with a parallel trivialization of $\mathcal{L}^{\otimes k}$. Its character\footnote{A character of the torsion group $T$ is a group
homomorphism $\chi:T\longrightarrow U(1)$ satisfying
$\chi(u+v)=\chi(u)\chi(v)$. In the present case it assigns a
holonomy phase to each torsion cycle.} on a torsion cycle $u$ satisfies $\operatorname{Hol}_{\mathcal L}(u)^m=\operatorname{Hol}_{\mathcal L}(u)^k=1$.

\noindent
Locally, this parallel trivialization is expressed
by the covariant condition $DX^r=dX^r-k\mathcal B^r=0$
\cite{M2}. With $d=\gcd(m,k)$, we define
\begin{align}
 K&=T[k]=\ker(k:T\longrightarrow T)=\frac md\Z_m\cong \mathbb{Z}_d,
 \\
 B&=T/kT=\Z_m/d\Z_m\cong \mathbb{Z}_d.
\end{align}
The circle-bundle description of $E_m$ over $T^2$ has a disk-bundle filling with an intersection matrix $(m)$ up to orientation. The corresponding torsional linking number is
$\lambda(x,y):=\operatorname{Link}_{\mathrm{tor}}
\langle x\mid y\rangle=xy/m\pmod{\Z}$
\cite{Mass}. It appears in the operator algebra motivated by \eqref{ward}. Unlike the ordinary integral intersection number, the torsional linking pairing detects torsion classes. For $a\in K$, we have $\lambda(a,ky)= \lambda(ka,y)=0$. Since the
torsion linking pairing is perfect\footnote{A bilinear pairing $e:K\times B\to U(1)$
is perfect if it induces isomorphisms
$K\cong\widehat B$ and $B\cong\widehat K$,
where $\widehat G=\Hom(G,U(1))$ denotes the
Pontryagin dual of $G$ \cite{FMS}.}, the annihilator of $K$ has order $m/d=|kT|$ and hence is precisely $kT$. The induced M2-brane torsional pairing is therefore perfect:
\begin{align}
 e{}&:K\times B\longrightarrow U(1),\notag\\
 e(a,[b])&=\exp(2\pi i\lambda(a,b)),~
 e(\tfrac md j,[b])=\exp(2\pi i jb/d).
\label{pair}
\end{align}
It induces a nontrivial phase for $d>1$. The perfectness of $e$ identifies
$B\cong\widehat K=\operatorname{Hom}(K,U(1))$
through $[b]\mapsto e(-,[b])$. This pairing must not be replaced by the restriction to $K\times K$, which can be degenerate. \footnote{For $m=12$, $k=6$, the generator $2\in K$ has self-linking $1/3$, whereas its pairing with $[1]\in B$ is $1/6$. The reduced dual is the quotient $B$, not a second copy of the subgroup embedded in $T$.} The group $K$ describes the level-restricted torsional
sector rather than the full group of flat 1-gerbe holonomies. For an oriented closed $E_m$, Poincar\'e duality gives $H^3(E_m;\Z)\cong\Z$ and $H_2(E_m;\Z)\cong\Z\oplus \mathbb{Z}$. Thus $H^2(E_m;\R/\Z)[k]\cong\Z_k\oplus \Z_k$ admits
nontrivial finite holonomy for $k>1$ despite the vanishing of their Dixmier--Douady class. To identify the finite refinement, the coefficient sequence $0\to\Z_k\to\R/\Z\xrightarrow{k}\R/\Z\to0$ yields, by the long exact sequence in cohomology \cite{Hatcher},
\begin{align}\label{exact}
 0\longrightarrow
 \frac{H^1(E_m;\mathbb{R}/\mathbb{Z})}
 {kH^1(E_m;\mathbb{R}/\mathbb{Z})}
 \xrightarrow{\bar{\delta}_k}
 H^2(E_m;\mathbb{Z}_k)
 \xrightarrow{\iota_*}
 H^2(E_m;\mathbb{R}/\mathbb{Z})[k]
 \longrightarrow 0.
\end{align}
The free-character summand $(\R/\Z)^2$ is divisible. The integral Bockstein for $0\to\Z\to\R\to\R/\Z\to0$ identifies the quotient of flat line characters by the connected torus with $\Tor H^2(E_m;\Z)$ \cite{FMS}. By naturality under reduction modulo $k$, the kernel $J$ is exactly the image of this integral torsion in $H^2(E_m;\Z_k)$ \footnote{We denote by $J=\ker\iota_*
=\operatorname{im}\bar{\delta}_k$
the finite subgroup appearing in \eqref{exact}.}, isomorphic to $B=T/kT$ by Poincar\'e duality \footnote{This treatment admits the study of the relative cohomology, but this topic is outside of the scope of the present paper.}. In particular $H^2(E_m;\Z_k)\cong\Z_k^2\oplus\Z_d$ as an abstract group. Under cap product, $J$ corresponds to the image of $T/kT$ in $H_1(E_m;\Z_k)$. Let $u$ generate $T$. The restriction of a finite character $\xi\in H^1(E_m;\Z_k)$ to $T$ is determined by $\xi(u)=(k/d)j\bmod k$, with $j\in\Z_d$. For $\eta\in J$ with cap dual $bu$ in $H_1(E_m;\Z_k)$, where $[b]\in B$,
\begin{align}
 &\exp\left(\frac{2\pi i}{k}\langle\xi\smile\eta,[E_m]_k\rangle\right)=\exp\left(\frac{2\pi i}{k}\xi(bu)\right).\label{cup}
\end{align}
The annihilator of $J$ consists of characters trivial on $T$. Taking the quotient by this annihilator identifies the first argument with $K$ through linking. Thus \eqref{pair} and \eqref{cup} give the same pairing on $K\times B$.
In the analysis of the invertible symmetries of the compactified M2-brane \cite{M2}, $dX^r$ couples to $\widetilde{\mathcal B}^r$, while the inflow term couples $\mathcal B^r$ to $d\widetilde{\mathcal B}^r$ at level $k$. The mixed Ward relation of surface and line generators motivates the exchange algebra. Equation \eqref{cup} fixes the integral normalization of the finite model\footnote{We use the exponential of the finite cup product to define the exchange phase.}. The finite refinement $J$, rather than the full group of surface holonomies or an ordinary integer intersection number, supplies its dual torsion label.

%%%%%%%%%%%%%%%%%%%%%%%%%%%%%%%%%
\section{Isomorphism of the Weyl algebras}\label{section:Isomorphism of the weyl algebras}
In $\mathcal K=\ell^2(K)$, the orthonormal  of states $\ket j$ label the torsion classes $(m/d)j\in K\subseteq T$ of the reduced M2-brane sector. In cyclic coordinates $K\cong B\cong\Z_d$, we denote $[b]$ by $b$ and write $\zeta=e^{2\pi i/d}$ and $e(a,b)=\zeta^{ab}$. The labels $a,b,j$ are understood in reduced cyclic coordinates modulo $d$. Motivated by the operators in \eqref{eq:2}, we define the action of the shift operator $\mathsf T_a$ and the winding operator $\mathsf W_b$ by
\begin{align}
 \mathsf T_a\ket{j}&=\ket{j+a},\quad\mathsf W_b\ket{j}=\zeta^{jb}\ket{j},
 \notag
 \\
 \mathsf W_b\mathsf T_a\ket{j}&=\zeta^{ab}\mathsf T_a\mathsf W_b\ket{j}.\label{weyl}
\end{align}
The operators $\mathsf T_1$ and $\mathsf W_1$ satisfy the same relations as the Weyl shift and clock operators $X$ and $Z$, respectively \cite{MUF}, \cite{McNulty:2024ggu}, and the pairing fixes their commutator phase. Writing $D_{a,b}=\mathsf T_a\mathsf W_b$, with $a,c\in K$ and $b,f\in B$, we find
\begin{align}
 D_{a,b}D_{c,f}
 &=\zeta^{bc}D_{a+c,b+f},
 \notag\\
 {D_{a,b}}^{\dagger}
 &=\zeta^{ab}D_{-a,-b},
 \notag\\
 \operatorname{Tr}\left(D_{a,b}\right)
 &=d\,\delta_{a,0}\delta_{b,0},
 \notag\\
 \operatorname{Tr}\left({D_{a,b}}^{\dagger}D_{c,f}\right)
 &=d\,\delta_{a,c}\delta_{b,f}.\label{weyl-product}
\end{align}
The trace follows because a nonzero shift has zero diagonal and a nontrivial character sums to zero. The $d^2$ mutually orthogonal matrices thus span $\End(\mathcal K)$. The product phase is a cocycle: $\zeta^{bc+(b+f)h}=\zeta^{fh+b(c+h)}$ for the third label $(h,i)$. Consequently, defining the cocycle
$\sigma((a,b),(c,f))=\zeta^{bc}$, we obtain
the map between the M2-brane torsion algebra and the finite Weyl--Heisenberg algebra
\begin{align}
 \Phi:\mathfrak A_{\mathrm{tor}}
 &\longrightarrow\mathfrak A_{\mathrm{WH}},
 \notag\\
 \Phi(D_{a,b})&=X^a Z^b,
 \label{iso}
\end{align}
where $\mathfrak A_{\mathrm{tor}}=\C_\sigma[K\oplus B]$
and $\mathfrak A_{\mathrm{WH}}=M_d(\C)$.
The map $\Phi$ defines a unital $*$-isomorphism, since it preserves the product and adjoint relations, while the orthogonality of the Weyl basis ensures its bijectivity. To construct the inverse map $\Phi^{-1}$ explicitly
\cite{McNulty:2024ggu}, we define the following operators acting on the reduced torsional states of the M2-brane:
\begin{align}
 \Pi_j&=\frac1d\sum_{b\in B}\overline{e(j,b)}\mathsf W_b,\notag\\
 \Pi_j\ket i&=\delta_{ji}\ket i,\qquad E_{ij}=\mathsf T_{i-j}\Pi_j,\notag\\
 E_{ij}\ket h&=\delta_{jh}\ket i,\notag\\
 E_{ij}E_{uv}&=\delta_{ju}E_{iv},\quad E_{ij}^\dagger=E_{ji}.\label{matrixunits}
\end{align}
The identification of matrix units yields $\Phi^{-1}(|i\rangle\langle j|)=E_{ij}$, and hence
\begin{align}
\mathfrak A_{\rm tor}\cong_*\mathfrak A_{\rm WH}\cong_* M_{\gcd(m,k)}(\C).
\end{align}
The reduced algebra is simple, with center $\C I$ and exchange phase determined by \eqref{cup}.

\noindent
For a perfect pairing $e$, write $\mathfrak A_e=\C_{\sigma_e}[K\oplus B]$, where $\sigma_e((a,b),(c,f))=e(c,b)$. In our cyclic coordinates, $\sigma_e=\sigma$ and $\mathfrak A_e=\mathfrak A_{\mathrm{tor}}$. For the torsion pairing in \eqref{pair},  $\mathfrak A_e$ describes the algebra of observables of the reduced torsional sector of the M2-brane. For perfect pairings $e,e'$ on $(K,B)$ and $(K',B')$, respectively, we require the $*$-isomorphism $\Phi_{f,g}:\mathfrak A_e\to\mathfrak A_{e^\prime}$ to map
$\mathsf T_a$ to $\mathsf T'_{f(a)}$ and $\mathsf W_b$
to $\mathsf W'_{g(b)}$, where $f,g$ are group isomorphisms. Comparing the commutators gives
\begin{align}
 \Phi_{f,g}(\mathsf W_b\mathsf T_a\mathsf W_b^{-1}\mathsf T_a^{-1})=e(a,b)I=e'(f(a),g(b))I.
\end{align}
Conversely, if $e'(f(a),g(b))=e(a,b)$, the unitary $U_f\ket a=\ket{f(a)}$ implements $\Phi_{f,g}$ by conjugation. Thus the paired groups determine the marked algebra up to isomorphism, including both labelled operator families. In particular, for fixed $e$ and $f\in\Aut(K)$ the dual map is uniquely determined by $g(b)=b\circ f^{-1}$, using $B\cong\widehat K$ by \eqref{pair}. The strict automorphism group is therefore $\Aut(K)$. If we also permit phases multiplying the distinguished generators, multiplicativity forces these phases to be characters of $K$ and $B$. Every such pair of characters is realized uniquely by conjugation with some $D_{x,y}$ modulo scalars, since
\begin{align}
 \operatorname{Ad}_{D_{x,y}}(\mathsf{T}_a)
 =e(a,y)\mathsf{T}_a&,\quad 
 \operatorname{Ad}_{D_{x,y}}(\mathsf{W}_b)
 =e(x,b)^{-1}\mathsf{W}_b,
 \notag
 \\
 \operatorname{Aut}_{*,\mathrm{pol}}(\mathfrak{A}_e)
 &\cong(K\oplus B)\rtimes\operatorname{Aut}(K).
 \label{autpol}
\end{align}
Here $\Aut_{*,\mathrm{pol}}$ preserves each of the two labelled Weyl families up to relabelling and phase, and the action in the semidirect product is $(x,y)\mapsto(f(x),g(y))$. Indeed the strict relabellings $\operatorname{Ad}_{U_f}$ split the projection onto $\Aut(K)$, and the kernel consists of the above phase transformations. For cyclic $K$, the group has order $d^2\varphi(d)$, where $\varphi$ is Euler's totient \footnote{Euler's totient function $\varphi(d)$ counts 
the positive integers up to $d$ that are coprime to $d$.}.
%%%%%%%%%%%%%%%%%%%%%%%%%%%%%%%%%%%%%%%%%%%%%%%%%%%%%%%%%%%%%%%%

\section{Explicit Morita equivalence}
\label{section: Explicit Morita equivalence}
The $*$-isomorphism \eqref{iso} implies ordinary Morita
equivalence. We make the relation between the two module categories explicit by constructing mutually inverse bimodules.
In our case, the finite pairing induced by parabolic monodromy and discrete level determines the holonomy observables of the reduced M2-brane.
The Morita construction allows us to distinguish the representation carrying these observables from the additional representation data preserved by
the categorical equivalence.

\noindent
Let $A=\mathfrak A_{\mathrm{tor}}\cong\End(\mathcal K)$
and $C=\mathfrak A_{\mathrm{WH}}=\End(\C^d)$.
Following the standard Morita construction \cite{Morita},
we consider the bimodules
\begin{align}
 {}_C P_A&=\C^d\otimes\mathcal K^*,
 \quad
 {}_A Q_C=\mathcal K\otimes(\C^d)^*,
\end{align}
with the action on $P$ given, for $x\in A$ and $y\in C$, by
\begin{align}
 y\triangleright p\triangleleft x&=ypx.
\end{align}
Here $P\cong\operatorname{Hom}_{\C}(\mathcal K,\C^d)$
and $Q\cong\operatorname{Hom}_{\C}(\C^d,\mathcal K)$,
with the left and right actions given by composition. In particular, their compatibility follows from associativeness $(yp)x=y(px)$.
The right action on $P$ incorporates the operators acting on the torsional states of the membrane, whereas the left action describes the corresponding operations in the Weyl representation. Thus, the bimodules provide a common space of linear maps between the representation carrying the level-restricted holonomies and the representation used in the MUB and MUF formalism.
\vspace{3mm}

\noindent
Choose the corresponding orthonormal bases
$\{\ket{v_{h}}\}_{h\in\Z_d}$ of $\mathcal K$ and $\{\ket{w_i}\}_{i\in\Z_d}$ of $\C^d$, consistently with the marked isomorphism \eqref{iso}, and write $p_{ih}=\ket{w_i}\langle v_{h}|$ and
$q_{t j}=\ket{v_{t}}\langle w_j|$. In cyclic coordinates, their bimodule actions are determined by the distinguished operators
\begin{align*}
 p_{ih}\mathsf W_b
 &=\zeta^{h b}p_{ih},
 \quad
 Z^b p_{ih}=\zeta^{ib}p_{ih},
 \\
 p_{ih}\mathsf T_a
 &=p_{i,h-a},
 \quad
 X^a p_{ih}=p_{i+a,h}.
\end{align*}
where $X^a$ and $Z^b$ denote the Weyl shift and clock operators \cite{MUF}, respectively, with indices taken modulo $d$. The character operators resolve the holonomy labels,
while the translations relate different torsional configurations. The left and right actions therefore retain the distinction between the two operator representations.

\noindent
The multiplication map
$\mu:P\otimes_A Q\to C$,
defined by $\mu(p\otimes_A q)=pq$ \cite{Quillen1996}, is balanced since
$(px)q=p(xq)$.
Let $E_{ht}
=\ket{v_{h}}\langle v_{t}|$ be the matrix units
of $A$. Recalling their construction in terms of the
holonomy projectors and torsional translations,
$E_{ht}=\mathsf T_{h-t}\Pi_{t}$ from \eqref{matrixunits},
we obtain
\begin{align}
 p_{ih}\otimes_A q_{t j}
 &=p_{i0}E_{0h}\otimes_A q_{t j}
 \notag\\
 &=p_{i0}\otimes_A E_{0h}q_{t j}
 \notag\\
 &=\delta_{ht}
 p_{i0}\otimes_A q_{0j}.
\end{align}
The Kronecker delta expresses the matching of the intermediate holonomy labels, while the translation
$\mathsf T_{-h}$ ensures that the resulting
balanced tensor is independent of the choice of intermediate label.

\noindent
Since
$\mu(p_{i0}\otimes_A q_{0j})
=\ket{w_i}\langle w_j|$,
the inverse is determined by the matrix units of $C$,
\begin{math}
 \mu^{-1}(\ket{w_i}\langle w_j|)
 =p_{i0}\otimes_A q_{0j}.
\end{math}
Interchanging $\mathcal K$ and $\C^d$ gives the bimodule isomorphism
$\nu:Q\otimes_C P\xrightarrow{\sim}A$,
defined by $\nu(q\otimes_C p)=qp$.
Associativity ensures the compatibility conditions
$\mu(p\otimes_A q)p'=p\nu(q\otimes_C p')$
and
$\nu(q\otimes_C p)q'=q\mu(p\otimes_A q')$.
Consequently, these data define an invertible Morita context for the reduced M2-brane model, where the balanced tensor product contracts the intermediate torsional labels without introducing additional representation degrees of freedom.

\noindent
The corresponding tensor-product functors
\begin{align}
 \mathcal M=P\otimes_A-:
 \cat{Mod}_{\rm fd}(A)\to\cat{Mod}_{\rm fd}(C)
\end{align}
and
\begin{align}
 \mathcal N=Q\otimes_C-:
 \cat{Mod}_{\rm fd}(C)\to\cat{Mod}_{\rm fd}(A)
\end{align}
are covariant and mutually inverse up to natural isomorphism. Here $\cat{Mod}_{\rm fd}(A)$ and
$\cat{Mod}_{\rm fd}(C)$ denote the categories of finite-dimensional left modules over $A$ and $C$, respectively.
Their actions on module morphisms are
$\mathcal{M}(f)=\operatorname{id}_P\otimes_A f$ and
$\mathcal{N}(g)=\operatorname{id}_Q\otimes_C g$.
From the membrane perspective, an $A$-linear morphism is compatible with both the torsional translations and the character operators $\mathsf W_b$, which distinguish the torsional holonomy labels through their associated phases.
Consequently, $\mathcal M$ transports not only the representations of the reduced torsional algebra but also the maps preserving its action.

\noindent
For an arbitrary left $A$-module $\mathcal S$, we obtain
\begin{align}
 \mathcal N\mathcal M(\mathcal S)
 &\cong (Q\otimes_C P)\otimes_A\mathcal S
 \notag\\
 &\cong A\otimes_A\mathcal S
 \cong\mathcal S.
\end{align}
For $s\in\mathcal S$, the natural isomorphism is given by
$q\otimes_C p\otimes_A s\mapsto(qp)s$.
Similarly, for $r$ in a left $C$-module $\mathcal R$, the reversed
composition is identified with $\mathcal R$ through
$p\otimes_A q\otimes_Cr\mapsto(pq)r$.
Naturality follows from module linearity \cite{Morita}. At this level, however, ordinary Morita equivalence does not distinguish the geometric origin of the torsional representation or the exchange phases determined by the linking pairing on $E_m$, whose identification requires the marked isomorphism \eqref{iso}.

\noindent
Since $\mathcal K$ is the unique simple $A$-module, up to isomorphism, every finite-dimensional left $A$-module admits a decomposition
\begin{align}
 \mathcal S\cong\mathcal K\otimes V,
\end{align}
where $V$ is a complex vector space of multiplicities and $A$ acts on the first factor. The representation $\mathcal K$ carries the level-restricted torsional labels, with dimension $d=\gcd(m,k)$, while $V$ accounts for the degrees of freedom not resolved by the reduced torsional algebra.
In particular, although the local covariant currents may vanish in the restricted sector of the
gauge-coupled membrane, the distinct global holonomies remain encoded in $\mathcal K$.

\noindent
In the holonomy basis of $\mathcal K$, each torsional label is associated with an isomorphic multiplicity space. The operators $\mathsf W_b$ distinguish these labels, whereas $\mathsf T_a$ connects them without acting on $V$. Consequently, the individual holonomy labels do not constitute independent superselection sectors with respect to the full reduced torsional algebra. Their interpretation as coherently connected physical configurations requires the realization of both operator families on the membrane Hilbert space.
\vspace{3mm}

\noindent
Using the canonical contraction
$\mathcal K^*\otimes_A\mathcal K\cong\C$,
the Morita functor satisfies
\begin{align}
 \mathcal M(\mathcal K\otimes V)
 &\cong
 (\C^d\otimes\mathcal K^*)
 \otimes_A(\mathcal K\otimes V)\notag\\
 &\cong
 \C^d\otimes
 (\mathcal K^*\otimes_A\mathcal K)
 \otimes V\notag\\
 &\cong\C^d\otimes V.
\end{align}
For $z\in V$, the corresponding natural isomorphism is
\begin{align}
 P\otimes_A(\mathcal K\otimes V)
 &\xrightarrow{\sim}\C^d\otimes V,\notag\\
 p\otimes_A(\ket v\otimes z)
 &\longmapsto p\ket v\otimes z,
\end{align}
which leaves the multiplicity space $V$ unchanged. This gives the commutative diagram
\begin{equation}
\begin{tikzcd}[column sep=5em,row sep=2em]
 \cat{Mod}_{\rm fd}(A)
 \arrow[r,"P\otimes_A-","\simeq"']
 &
 \cat{Mod}_{\rm fd}(C)
 \\
 \cat{Vect}_{\rm fd}
 \arrow[u,"\mathcal K\otimes-"]
 \arrow[ur,"\C^d\otimes-"']
 &
\end{tikzcd}
\label{morita-diag}
\end{equation}
where commutativity is understood up to natural isomorphism. Since $\mathcal K$ and $\C^d$ are the unique simple modules, up to isomorphism, of their respective matrix algebras, we obtain
\begin{align}
 \cat{Mod}_{\rm fd}(A)
 \simeq\cat{Mod}_{\rm fd}(C)
 \simeq\cat{Vect}_{\rm fd}.
\end{align}
The diagram \eqref{morita-diag} separates the multiplicity data from the distinguished representation
whose dimension is determined by the compatibility between the parabolic monodromy and the discrete
level. For two left $A$-modules with multiplicity spaces $V$ and $V'$, respectively,
\begin{align}
 \operatorname{Hom}_A
 (\mathcal K\otimes V,\mathcal K\otimes V')
 &\cong
 \operatorname{Hom}_{\C}(V,V').
\end{align}
In particular,
\begin{align}
 \End_A(\mathcal K\otimes V)
 &=I_{\mathcal K}\otimes\End(V).
\end{align}
so operators commuting with the entire torsional
algebra act only on the multiplicity factor.
With a Hermitian inner product on $V$, an $A$-linear endomorphism
$f=I_{\mathcal K}\otimes f_V$ satisfies
\begin{align*}
 \langle i,z'|f|j,z\rangle
 &=\delta_{ij}
 \langle z'|f_V|z\rangle.
\end{align*}
Thus, processes preserving the full torsional algebra cannot induce transitions between different holonomy labels, and their matrix elements are independent of the particular holonomy.
The same property holds in the complementary polarization of $\mathcal K$.

\noindent
If the reduced algebra admits a realization on the physical Hilbert space of the M2-brane and the membrane evolution commutes with its action, the Hamiltonian cannot split the multiplets associated with the distinguished torsional representation. In this sense, the arithmetic relation between the monodromy and the discrete level may constrain the spectral multiplicities of the membrane. This anticipates the representation-theoretic factorization in Section~\ref{section:examples}.
A detailed spectral analysis is beyond the scope of this work.

\noindent
Unlike the $*$-isomorphism $\Phi$, ordinary Morita equivalence need not preserve either the dimension
$d=\gcd(m,k)$ or the distinguished Weyl generators. \footnote{Here, Morita equivalence concerns ordinary
complex-linear module categories of associative algebras.}
This distinction is also reflected in the Picard group $\Pic(A)$ of invertible $A$-bimodule classes. Since
\begin{align}
 A\otimes_\C A^{\mathrm{op}}
 \cong M_{d^2}(\C),
\end{align}
the regular bimodule $A$ is its unique simple module, up to isomorphism. Thus, every finite-dimensional complex-linear $A$-bimodule is isomorphic to $A^{\oplus h}$ \cite{Morita}. If its inverse is isomorphic to $A^{\oplus r}$, invertibility requires
\begin{align}
 A^{\oplus h}\otimes_A A^{\oplus r}
 &\cong A^{\oplus hr}\cong A,
\end{align}
and hence $hr=1$. Consequently,
\begin{align}
 \Pic(A)\cong\{1\}.
\end{align}
In contrast, the automorphism group \eqref{autpol}
has order $d^2\varphi(d)$, retaining transformations
of the Weyl families determined by the reduced
torsion that are invisible to ordinary Picard classes.
For instance, conjugation by a torsional translation
changes the character operator according to
$\mathsf T_a\mathsf W_b\mathsf T_a^{-1}
=e(a,b)^{-1}\mathsf W_b$.
Nevertheless, the associated twisted bimodule
belongs to the identity class in $\Pic(A)$,
since this automorphism is inner.
Thus, the triviality of $\Pic(A)$ does not imply
the absence of nontrivial transformations of
the torsional operators. Rather, their action on the
holonomy labels and dual characters is not
distinguished by ordinary invertible bimodule
classes.
\vspace{3mm}

\noindent
The ordinary Morita class is therefore independent
of $d$, whereas the complementary polarizations
retain the dependence on $\gcd(m,k)$ through their
mutual overlap. From the membrane perspective,
the character operators probe the distribution
of torsional holonomies, while the translation
correlators probe coherence between their labels.
The transport of MUB and MUF consequently requires
the identification of these distinguished operators
through the marked isomorphism \eqref{iso}.
In particular, MUB encode the arithmetic dependence
of the complementary polarizations, whereas MUF
retain additional information about the state
through its torsional correlators.
As we shall see under finite subgroup projection,
these quantum overlaps may change while the
ordinary Morita class remains invariant.
%%%%%%%%%%%%%%%%%%%%%%%%%%%%%%%%%%%%%%%%%%

\section{Transport of MUB and MUF}\label{section:Transport of MUB and MUF}

\noindent
The marked $*$-isomorphism \eqref{iso} identifies the
torsional translation and character operators with
the shift and clock operators of the Weyl--Heisenberg
representation. Choosing the corresponding bases
consistently, the unitary identification
$U:\mathcal K\to\C^d$ implements
$\Phi(O)=UOU^\dagger$, with
\begin{align}
 U\mathsf T_a&=X^aU,\notag\\
 U\mathsf W_b&=Z^bU.
\end{align}
Thus, the exchange phase determined by the
level-restricted torsion pairing is preserved
in the Weyl representation. For $O_j\in A$
and a density operator $\rho$, we have
\begin{align}
 \rho'&=U\rho U^\dagger,\quad O_j'=\Phi(O_j),
 \notag\\
 \Tr_{\C^d}(\rho' O_1'\cdots O_N')
 &=\Tr_{\mathcal K}(\rho O_1\cdots O_N),
 \notag\\
 \langle U\phi|U\psi\rangle
 &=\langle\phi|\psi\rangle.
 \label{transport}
\end{align}
It follows from \eqref{transport} that mutual unbiasedness, rank, tightness and Gram spectra are preserved
under this marked correspondence, allowing us
to study the quantum complementarity of the
torsional sector through the MUF formalism of
\cite{MUF}.
\vspace{3mm}

\noindent
The distinguished basis $\{\ket j\}_{j\in K}$
diagonalizes the character operators $\mathsf W_b$.
A complementary description of the same torsional
sector is obtained by diagonalizing the translations.
For $b\in B$, define
\begin{align}
 &\ket{\widetilde b}
 =d^{-1/2}\sum_{j\in K}
 \overline{e(j,b)}\ket j,
 \notag\\
 &\mathsf T_a\ket{\widetilde b}
 =e(a,b)\ket{\widetilde b},
 \quad
 \langle\widetilde b|\widetilde f\rangle
 =\delta_{b,f},
 \notag\\
 &c_{\mathrm{MUB}}\mathrel{=}|\langle j|\widetilde b\rangle|^2
 =\frac1d=\frac1{\gcd(m,k)}.
 \label{mub}
\end{align}
The orthogonality follows from the perfectness of
the pairing $e$. Hence, the reduced torsion classes
and their dual characters determine two mutually
unbiased bases in the sense of \cite{WF}, \cite{MUF}.
A state with a definite torsional label has a
uniform probability distribution in the translation
eigenbasis. The corresponding complementarity is
therefore fixed by the monodromy and the discrete
level through $d=\gcd(m,k)$.
This construction holds also in composite dimension
\cite{McNulty:2024ggu}.
\vspace{3mm}

\noindent
The change of polarization is natural under
isomorphisms preserving the torsion pairing.
Consider group isomorphisms $f:K\to K'$ and
$g:B\to B'$ satisfying
$e'(f(a),g(b))=e(a,b)$.
The unitary maps
$U_f\ket a=\ket{f(a)}$ and
$U_g\ket b=\ket{g(b)}$ preserve the corresponding
Weyl actions. Here $\ket b$ is a basis vector of $\ell^2(B)$, while $\ket{\widetilde b}$ belongs to $\ell^2(K)$. Defining the Fourier transformation by
\begin{align}
 \mathcal F_e\ket a
 =d^{-1/2}\sum_{b\in B}e(a,b)\ket b,
\end{align}
we obtain the commutative diagram
\begin{equation}
\begin{tikzcd}[column sep=large,row sep=2.2em]
 \ell^2(K)
 \arrow[r,"\mathcal F_e"]
 \arrow[d,"U_f"']
 &
 \ell^2(B)
 \arrow[d,"U_g"]
 \\
 \ell^2(K')
 \arrow[r,"\mathcal F_{e'}"']
 &
 \ell^2(B').
\end{tikzcd}
\label{diagram}
\end{equation}
Indeed, the coefficient at $g(b)$ along both
paths is $e(a,b)/\sqrt d$. Moreover,
$\mathcal F_e\ket{\widetilde b}=\ket b$.
The complementary bases are thus determined
by the paired torsional groups rather than
by a particular choice of their generators.

\subsection*{Arithmetic of polarizations.}

\noindent
Beyond the two distinguished bases in \eqref{mub},
the Weyl algebra \eqref{iso} admits further
polarizations, defined as maximal isotropic
subgroups $L\leq K\oplus B$ of order $d$ (see also related stabilizer group constructions in \cite{Singal:2022dqu}).
Write $v=(a,b)\in K\oplus B$ and $D_v=D_{a,b}$. After rephasing the commuting Weyl operators
to obtain an ordinary representation of $L$,
the character projectors are
$\Pi_{L,\chi}=d^{-1}\sum_{v\in L}
\overline{\chi(v)}D_v^{(L)}$
\cite{McNulty:2024ggu}.
Weyl orthogonality implies that these projectors
have rank one and satisfy
\begin{align}
 \Tr(\Pi_{L,\chi}\Pi_{L',\psi})
 =\frac1d,
 \qquad L\cap L'=\{0\}.
\end{align}
For nontrivial intersections, the overlap is
either $|L\cap L'|/d$ or zero, depending on
character compatibility. Hence, mutually
transverse polarizations yield precisely
the mutually unbiased eigenbases of this
Weyl construction \cite{McNulty:2024ggu}.
\vspace{3mm}

\noindent
Two transverse polarizations give
$K\oplus B=L\oplus L'$. The perfect pairing and the primary decomposition imply that both summands are cyclic of order $d$. Further polarizations transverse to $L'$ are parametrized
by slopes $s\in\Z_d$, with two such polarizations being transverse precisely when $s-s'$ is a unit modulo $d$ \cite{McNulty:2024ggu}.
Their slopes must therefore be distinct modulo the smallest prime divisor $p_*$ of $d$. The slopes $0\leq s<p_*$, together with $L'$, attain the maximum number of pairwise transverse cyclic Weyl polarizations,
\begin{align}
 N_{\rm pol}(d)
 =1+\min_{\substack{p\mid d\\p\text{ prime}}}p,
 \qquad d>1.
 \label{polbound}
\end{align}
For $d>1$, a complete set of $d+1$ cyclic Weyl MUB exists if and only if $d=\gcd(m,k)$ is prime.
Thus, the monodromy and the discrete level
determine not only the overlap \eqref{mub},
but also the number of complementary
polarizations compatible with the torsional
algebra.\footnote{The bound concerns cyclic
Weyl polarizations rather than arbitrary MUB.}

%%%%%%%%%%%%%%%%%%%%%%%%%%%%%%%%%%%%%%%%%
\subsection*{Circulant frame transport.}

\noindent
Consider a normalized state
$\ket\Omega=\sum_j f_j\ket j$ and its torsional
translation orbit $\ket{\phi_a}=\mathsf T_a\ket\Omega$, with $a\in K$.
By \eqref{iso} and \eqref{transport}, this orbit
corresponds to the Weyl-generated family
of \cite{MUF}. Writing its vectors as the columns
of $M$, we obtain
\begin{align}
 M&=\sum_j f_j\mathsf T_j,
 \quad M_{j,a}=f_{j-a},
 \notag\\
 \Gamma_{a,c}
 &=(M^\dagger M)_{a,c}
 =\bra\Omega\mathsf T_{c-a}\ket\Omega.
 \label{gram}
\end{align}
The Gram matrix is therefore determined by
the translation correlators of the reduced
torsional sector. Using the dual basis
\eqref{mub}, with probabilities
$p_b=|\langle\widetilde b|\Omega\rangle|^2$,
we obtain
\begin{align}
 \operatorname{spec}\Gamma&=\{dp_b\}_{b\in B},
 \notag\\
 \operatorname{rank}\Gamma
 &=\#\{b\in B:p_b>0\}.
\end{align}
Hence, the translation orbit spans the entire
torsional representation, if and only if every
dual character has nonzero probability. For strictly positive $p_b$, the circulant completion of \cite{MUF} constructs a second normalized frame using a circulant unitary Hadamard matrix $H$, with entries $H_{j,a}=h_{j-a}$ satisfying $|h_{j-a}|=d^{-1/2}$.
\footnote{Such matrices exist in every cyclic
dimension. See also \cite{McNulty:2024ggu}.}
Defining
\begin{align}
 R&=d^{-1}\Tr(\Gamma^{-1}),
 \quad N=R^{-1/2}(M^\dagger)^{-1}H,
\end{align}
the circulant structure ensures normalization
of its columns, while $M^\dagger N=R^{-1/2}H$
gives the common overlap
\begin{align}
 c_{\mathrm{MUF}}
 &=|(M^\dagger N)_{i,j}|^2
 =\frac1{\Tr(\Gamma^{-1})}=\frac{d}{\sum_b p_b^{-1}}\leq\frac1d=c_{\mathrm{MUB}}.
 \label{muf}
\end{align}
Equality holds precisely for $p_b=1/d$.
Unlike \eqref{mub}, the overlap \eqref{muf}
contains information about the state through
the torsional correlators \eqref{gram}.

\noindent
More generally, the spectrum of the frame
operator implies $\min_b p_b\leq c_{\mathrm{MUF}}\leq\max_b p_b$
\cite{MUF}. For two mutually unbiased circulant frames with spectral probabilities $p_b$ and $q_b$, one has $c_{\mathrm{MUF}}=\sum_b p_bq_b$, with
$q_b=p_b^{-1}/\sum_f p_f^{-1}$ for the
completion above. Introducing the uniform
distribution $u_b=1/d$ and
$\chi^2(u\Vert p)=\sum_b(u_b-p_b)^2/p_b$,
equation \eqref{muf} becomes
\begin{align}
 c_{\mathrm{MUF}}
 =\frac{1}{\gcd(m,k)
 \bigl(1+\chi^2(u\Vert p)\bigr)}.
 \label{chisq}
\end{align}
Thus, within this completion, the departure from the MUB overlap is controlled by the nonuniformity of the dual torsional probabilities. As some $p_b\to0$, the orbit approaches a singular
frame and $c_{\mathrm{MUF}}\to0$.

\subsection*{SIC orbits and arithmetic obstruction.}

\noindent
To incorporate both distinguished families of operators, namely the torsional translations $\mathsf T_a$ and character operators $\mathsf W_b$ defined in \eqref{weyl}, consider the full Weyl  orbit of $\rho=\ket{\Omega}\bra{\Omega}$,
with correlators $C_v=\Tr(\rho D_v)$.
Weyl orthogonality gives
\begin{align}
 \rho&=\frac1d\sum_v\overline{C_v}D_v,\quad
 \Tr\rho^2=1.
\end{align}
Hence, the reduced torsional state is completely determined by its Weyl correlators. Since $C_0=1$, equal squared moduli of the nontrivial correlators require
\begin{align}
 |C_v|^2
 =\frac1{\gcd(m,k)+1},
 \qquad v\ne0.
\end{align}
For $d>1$, this condition defines a Weyl-covariant symmetric informationally complete measurement (SIC), with effects $d^{-1}D_v\rho D_v^\dagger$
\cite{Appleby}, \cite{MUF}.

\noindent
For even $d$, the subgroup $K$ contains a nonzero element $a$ of order two, corresponding to $m/2$ in the original torsion group $T$. By perfectness of the pairing, there exists $b\in B$ such that $e(a,b)=-1$. For real amplitudes $f_j$, shifting the summation index by $a$ gives
\begin{align}
 C_{a,b}
 &=\sum_j f_{j+a}f_j e(j,b)=e(a,b)C_{a,b}
 =-C_{a,b}.
\end{align}
The resulting vanishing correlator is incompatible with the SIC condition (see also Proposition~7 of \cite{MUF}). We therefore obtain
\begin{align}
 \text{Real SIC fiducial}
 \quad\Longrightarrow\quad
 \gcd(m,k)\equiv1\pmod 2.
 \label{sic-obstruction}
\end{align}
Thus, an even monodromy index and an even discrete level cannot simultaneously support a real SIC fiducial in the distinguished torsional basis. The obstruction is associated with the order-two torsion class and its nontrivial pairing with a dual character. Odd $d$ removes this obstruction, but does not guarantee the existence of a fiducial.
Combining \eqref{polbound} and \eqref{sic-obstruction}, a reduced sector admitting both a complete set of cyclic Weyl MUB and a real SIC fiducial necessarily has $\gcd(m,k)$ equal to an odd prime.
\vspace{3mm}

\noindent
Finally, the torsional probabilities $r_j=|f_j|^2$ of a SIC fiducial satisfy
$C_{0,b}=\sum_jr_j\zeta^{jb}$. Fourier inversion of the SIC condition gives \cite{MUF}
\begin{align}
 \sum_jr_jr_{j+s}
 =\frac1d\sum_b|C_{0,b}|^2\zeta^{-bs}
 =\frac{1+\delta_{s,0}}{d+1}.
 \label{auto}
\end{align}
In particular, their collision entropy\footnote{The collision
entropy, or R\'enyi entropy of order two, is defined as $H_2(r)=-\log\sum_j r_j^2$, where $\sum_j r_j^2$ is the probability that two independent samples from the same distribution coincide \cite{Rastegin:2013yld}.}
is $H_2(r)=\log((\gcd(m,k)+1)/2)$.
These restrictions concern the reduced torsional representation rather than the dynamics of the full membrane.

%%%%%%%%%%%%%%%%%%%%%%%%%%%%%%%%%%%%%%%%%%%%%%%%%%%%%%%%%%%%%%%
\section{Tensor structure and Tannakian reconstruction}
\label{sec:tannakian}

\noindent
The ordinary Morita equivalence established in
\eqref{morita-diag} does not recover the distinguished torsional labels or their exchange phases. To retain this information, we lift the projective representation with multiplication law \eqref{weyl-product} to the finite Heisenberg extension associated with the torsion pairing \cite{FMS},
\begin{align}
 1\longrightarrow\mu_d
 \longrightarrow H_d
 \longrightarrow K\oplus B
 \longrightarrow 1,
 \label{heisenberg-extension}
\end{align}
where $\mu_d$ is the group of $d$-th roots of unity. The multiplication is determined by the cocycle
in \eqref{weyl-product},
\begin{align}
 (z,a,b)(w,c,f)
 &=(zw e(c,b),a+c,b+f),
 \notag\\
 [(1,a,b),(1,c,f)]
 &=(e(c,b)e(a,f)^{-1},0,0).
 \label{heisenberg-group}
\end{align}
The perfectness of $e$ implies
$Z(H_d)=[H_d,H_d]\cong\mu_d$ for $d>1$.
Consequently, the order of the extension is
\begin{align}
 |H_d|=d^3=\gcd(m,k)^3.
 \label{heisenberg-order}
\end{align}
Unlike the ordinary Morita class, the finite extension retains the order of the exchange phases determined by the surviving torsion.

\noindent
The representation $(z,a,b)\mapsto zD_{a,b}$ on $\mathcal K$ is faithful and irreducible. Moreover, the pairing-preserving isomorphisms considered in Section~\ref{section:Isomorphism of the weyl algebras} induce group isomorphisms
$(z,a,b)\mapsto(z,f(a),g(b))$.
Pullback along their inverses therefore gives symmetric tensor equivalences between the corresponding representation categories.
\vspace{3mm}

\noindent
The category $\cat{Rep}(H_d)$ is symmetric, rigid and semisimple \cite{EGNO}. In contrast to the module category of the single matrix block in \eqref{iso}, it contains representations with different central characters.
For $r\in\Z_d$, writing $\cat{C}_r$ for the full subcategory with central action $z\mapsto z^r$, we obtain
\begin{align}
 \cat{Rep}(H_d)
 &=\bigoplus_{r\in\Z_d}\cat{C}_r,\quad
 \cat{C}_r\otimes\cat{C}_{r'}
 \subseteq\cat{C}_{r+r'},
 \quad
 (\cat{C}_r)^*=\cat{C}_{-r}.
 \label{central-grading}
\end{align}
Here, the central character labels the projective exchange phase of a representation and should
not be confused with the original discrete level $k$ or the compact-direction index $r=1,2$ introduced in Section~2. The distinguished torsional representation $\mathcal K$ belongs to $\cat{C}_1$, whereas its
dual belongs to $\cat{C}_{-1}$.

\noindent
Let $S$ denote the distinguished irreducible representation on $\mathcal K$. The tensor product $S\otimes S^*\cong\End(\mathcal K)$ carries the
conjugation action of $H_d$. In the Weyl basis, this action is diagonal,
\begin{align}
 \operatorname{Ad}_{D_{a,b}}(D_{c,f})
 =e(c,b)e(a,f)^{-1}D_{c,f}.
 \label{weyl-conjugation}
\end{align}
By perfectness of the pairing, the characters appearing in \eqref{weyl-conjugation} exhaust $\widehat{K\oplus B}$. We therefore obtain the fusion rule and the group of invertible objects
\begin{align}
 S\otimes S^*
 &\cong
\bigoplus_{\chi\in\widehat{K\oplus B}}\chi,
 \notag\\
 \operatorname{Inv}(\cat{Rep}(H_d))
 &\cong\widehat{K\oplus B}
 \cong\Z_d^2.
 \label{fusion-picard}
\end{align}
Indeed, the invertible objects are precisely the one-dimensional representations, which require the factorisation of all the elements through the abelianisation of $H_d$.

\noindent
In particular, the product of the distinguished representation and its dual contains $d^2$ invertible sectors with trivial central action. These sectors are labeled by the same paired groups that determine the Weyl correlators in
Section~\ref{section:Transport of MUB and MUF}. The difference between the categories is therefore,
\begin{align}
 \Pic(A)&\cong\{1\},
 \notag\\
 \operatorname{Inv}(\cat{Rep}(H_d))
 &\cong\Z_{\gcd(m,k)}^2.
 \label{picard-comparison}
\end{align}
The first group classifies invertible bimodule classes, whereas the second retains the one-dimensional representations of the finite torsional extension. Furthermore, $\chi\otimes S\cong S$ for every $\chi\in\widehat{K\oplus B}$, since the sector $\cat{C}_1$ has a unique irreducible representation. The character action on $S$ is implemented by the Weyl conjugations already obtained in Section~\ref{section:Isomorphism of the weyl algebras}. Thus, the phase
transformations contained in \eqref{autpol} are recovered through the action of the
invertible objects on the distinguished
representation.

\noindent
The dependence of the tensor structure on the monodromy becomes more explicit in the remaining central sectors. For the central character $r$, the commutator in \eqref{heisenberg-group} is raised
to the $r$-th power. Its radical is
\begin{align}
 \operatorname{Rad}_r
 &=
 \{(a,b)\in\Z_d^2:
 ra=rb=0\pmod d\},
 \notag\\
 |\operatorname{Rad}_r|
 &=g_r^2,
 \qquad g_r=\gcd(r,d).
 \label{central-radical}
\end{align}
\noindent
By \eqref{central-radical}, the twisted group algebra with cocycle $\sigma^r$, where $\sigma$ is the cocycle associated with the multiplication law \eqref{weyl-product}, has center of dimension $g_r^2$.
Semisimplicity and character twisting give
\begin{align}
 \C_{\sigma^r}[K\oplus B]
 \cong
 \bigoplus_{s=1}^{g_r^2}
 M_{d/g_r}(\C).
 \label{central-decomposition}
\end{align}
Let $S_{r,s}$ denote the simple representations associated with these matrix blocks.\footnote{Character
twisting acts transitively on the central characters of the twisted group algebra, so all matrix blocks have the same dimension $d_r^2$. Since the algebra has
dimension $d^2$, one obtains $g_r^2d_r^2=d^2$, and hence
$\dim S_{r,s}=d_r=d/g_r$.}
Fixing a radical character produces a non-degenerate exchange pairing on $(K\oplus B)/\operatorname{Rad}_r$. The construction \eqref{mub} therefore yields
\begin{align}
 c_{\mathrm{MUB}}^{(r)}
 =\frac{g_r}{d}
 =\frac{\gcd(r,\gcd(m,k))}{\gcd(m,k)}.
 \label{central-mub}
\end{align}
Thus, the complementarity depends on the central character $r$ and the surviving torsion, and is the same for all irreducible representations within $\cat{C}_r$. For $g_r=d$, the representation is
one-dimensional and complementarity is trivial. By \eqref{central-grading}, the tensor product $S\otimes S$ belongs to $\cat{C}_2$. Character orthogonality and
\eqref{central-decomposition} give
\begin{align}
 S\otimes S
 \cong
 \bigoplus_{s=1}^{g_2^2}
 S_{2,s}^{\oplus d/g_2},
 \qquad g_2=\gcd(2,d).
 \label{self-fusion}
\end{align}
Indeed, the character $\chi_S$ vanishes outside the center, where $\chi_S(z)=dz$, so each multiplicity is $d/g_2$.
For odd $d$, the product contains a single simple type, i.e., a unique irreducible representation type of the torsional algebra $\C_{\sigma^2}[K\oplus B]$ in the central sector $r=2$, with multiplicity $d$, whereas for even $d$ it contains four simple types with multiplicity $d/2$. The order-two torsion associated with the
SIC obstruction \eqref{sic-obstruction} also determines this splitting through
$\operatorname{Rad}_2$.\footnote{These fusion rules concern representations of $H_d$.}

\noindent
To reconstruct the finite Heisenberg extension, we introduce the forgetful fiber functor $\omega:\operatorname{Rep}(H_d)\to\cat{Vect}_{\rm fd}$, which assigns to each representation $(V,\rho)$ its underlying vector space $V$, preserving morphisms and tensor products \cite{EGNO}, \cite{DM}. The tensor automorphisms of $\omega$ allow us to recover the group $H_d$ through Tannakian
reconstruction.

\noindent
Following \cite{DM}, let
$\mathscr R=\C[H_d]$ be the regular representation. Naturality with respect to the intertwiners $f_v:\mathscr R\to W$ for any representation $W$ and $v\in W$, defined by $f_v(h)=\rho_W(h)v$, implies that every natural endomorphism $\tau$ of $\omega$ satisfies $\tau_W(v)=\rho_W(x)v$, where
$x=\tau_{\mathscr R}(1)$.
Tensor and unit compatibility require
$\Delta(x)=x\otimes x$ and $\epsilon(x)=1$,
so that $x$ is a group-like element \footnote{Equivalently, the coend of the fiber functor $\omega$ reconstructs the function Hopf algebra
$\C^{H_d}$ \cite{EGNO}.}.
Consequently,
\begin{align}
 \operatorname{EndNat}(\omega)
 &\cong\C[H_d],\notag\\
 \operatorname{Aut}^{\otimes}(\omega)
 &\cong H_d,\notag\\
 \operatorname{Aut}^{\otimes}
 (\operatorname{id}_{\cat{Rep}(H_d)})
 &\cong Z(H_d).
 \label{tannaka}
\end{align}
The last identity follows from requiring the components to be intertwiners.

\noindent
Combining \eqref{tannaka} and \eqref{fusion-picard}, we recover the reduced torsional dimension and the MUB overlap \eqref{mub},
\begin{align}
 \gcd(m,k)
 &=|Z(H_d)|
 =|\operatorname{Inv}(\cat{Rep}(H_d))|^{1/2},
 \label{torsion-reconstruction}\\
 c_{\mathrm{MUB}}
 &=\frac1{|Z(H_d)|}
 =\frac1{\sqrt{|\operatorname{Inv}(\cat{Rep}(H_d))|}}.
 \label{categorical-mub}
\end{align}
Unlike ordinary Morita equivalence
\eqref{morita-diag}, the tensor structure retains the dependence of quantum complementarity on the surviving torsion. The pairing $e$ is recovered once the marked polarizations and central character are specified, whereas the individual parameters $m,k$ and the state-dependent MUF probabilities in \eqref{muf} are not reconstructed. The subgroup projection outlined below illustrates this distinction.

%%%%%%%%%%%%%%%%%%%%%%%%%%%%%%%%%%%%%%%%%%%%%%%%%%%%%%%

%%%%%%%%%%%%%%%%%%%%%%%%%%%%%%%%%%%%%%%%%%
\section{Finite subgroup projection}
\label{sec:projection}
Consider in the reduced algebra \eqref{iso}, a subgroup $L_0\leq K$, with $\ell=|L_0|$, and impose invariance under its translations. The corresponding orthogonal projector, normalized coset states and invariant subspace are
\begin{align}
 \Pi_{L_0}&=\frac1\ell\sum_{h\in L_0}\mathsf T_h,
 \quad \Pi_{L_0}^2=\Pi_{L_0}=\Pi_{L_0}^\dagger,\notag\\
 \ket{[a]}_{L_0}&=\frac1{\sqrt\ell}
 \sum_{h\in L_0}\ket{a+h},\notag\\
 \Pi_{L_0}\mathcal K&\cong\ell^2(K/L_0),
 \qquad d'=\frac{d}{\ell}.
 \label{torsion-projection}
\end{align}
Thus, the projection identifies torsional labels belonging to the same coset, reducing the dimension of the distinguished representation.

\noindent
The character operators preserving this subspace are precisely those labeled by the annihilator $L_0^\perp=\{b\in B:e(h,b)=1,\ \forall h\in L_0\}$.
Indeed, the character orthogonality gives,
\begin{align}
 \Pi_{L_0}\mathsf W_b\ket{[a]}_{L_0}
 &=\frac{e(a,b)}{\ell}
 \sum_{h\in L_0}e(h,b)\ket{[a]}_{L_0}=\mathbf{1}_{L_0^\perp}(b)
 e(a,b)\ket{[a]}_{L_0}.
 \label{projected-character}
\end{align}
All translations descend to $K/L_0$, whereas only the characters in $L_0^\perp$ survive. The induced pairing $\bar e([a],b)=e(a,b)$ is perfect on $(K/L_0)\times L_0^\perp$, so the
constructions of Sections~\ref{section:Isomorphism of the weyl algebras} and~\ref{section:Transport of MUB and MUF} apply to the projected sector.

\noindent
In particular, the projected algebra and its complementary overlap become,
\begin{align}
 \Pi_{L_0}\mathfrak A_{\rm tor}\Pi_{L_0}
 &\cong M_{d'}(\C),\notag\\
 c'_{\mathrm{MUB}}
 &=\frac1{d'}
 =\frac{\ell}{\gcd(m,k)}.
 \label{projected-mub}
\end{align}
Nevertheless, the original and projected algebras remain Morita equivalent. Setting $p=\Pi_{L_0}$, the corner bimodules $Ap$ and $pA$ give the
multiplication isomorphisms \cite{Morita}
\begin{align}
 Ap\otimes_{pAp}pA&\cong A,\notag\\
 pA\otimes_A Ap&\cong pAp.
 \label{corner}
\end{align}
The projection itself is not an algebra
isomorphism.\footnote{For $b\notin L_0^\perp$, one has $p\mathsf W_b p=p\mathsf W_{-b}p=0$, whereas $p\mathsf W_b\mathsf W_{-b}p=p$. Hence compression is not multiplicative in general.}

\noindent
The tensor reconstruction \eqref{tannaka}
applied to the reduced pairing yields the finite Heisenberg extension $H_{d'}$ of order $(d')^3$. Consequently, the categorical overlap \eqref{categorical-mub} becomes
\begin{align}
 c'_{\mathrm{MUB}}
 &=\frac1{|Z(H_{d'})|}
 =\ell\,c_{\mathrm{MUB}}.
\end{align}
Thus, although the ordinary Morita class remains unchanged, the tensor structure distinguishes the original and projected torsional representations whenever $\ell>1$.

\noindent
The projection also modifies the arithmetic conditions \eqref{polbound} and
\eqref{sic-obstruction}. A complete set of cyclic Weyl MUB exists in the projected sector when $d'=d/\ell$ is prime, while a real SIC fiducial
requires $d'$ to be odd. In particular, projecting by a subgroup whose order contains the entire $2$-primary factor of $d$ removes the parity obstruction associated with the order-two torsion.
This does not guarantee the existence of a real SIC fiducial.

\noindent
For example, $d=6$ and $L_0=\{0,3\}$ give
$d'=3$ and $L_0^\perp=\{0,2,4\}$, with primitive exchange phase $e^{2\pi i/3}$. The projection changes the MUB overlap from $1/6$ to $1/3$, admits a complete set of four cyclic Weyl MUB and removes the even-dimensional SIC obstruction.

\noindent
The projection has a corresponding frame
interpretation. In the dual polarization
\eqref{mub}, $\Pi_{L_0}$ acts as the identity on characters in $L_0^\perp$ and vanishes on the remaining ones. For a normalized state $\ket\Omega$, let
$s_{L_0}=\sum_{b\in L_0^\perp}p_b>0$
be the probability retained by the projection. The normalized projected state
$\Pi_{L_0}\ket\Omega/\sqrt{s_{L_0}}$ has spectral probabilities $p'_b=p_b/s_{L_0}$ for $b\in L_0^\perp$. If all retained probabilities are nonzero, equation \eqref{muf} gives
\begin{align}
 c'_{\mathrm{MUF}}
 &=\frac{d'}{\displaystyle
 s_{L_0}\sum_{b\in L_0^\perp}p_b^{-1}}.
 \label{reducedmuf}
\end{align}
For uniform weights, this reduces to
\eqref{projected-mub}. More generally, the
projection changes the MUF overlap through
the redistribution of the surviving spectral
probabilities.

\noindent
For $d=6$, $L_0=\{0,3\}$ and
$(p_b)_{b\in B}=(4,2,1,2,1,2)/12$, one obtains
$(p'_b)_{b\in L_0^\perp}=(2/3,1/6,1/6)$, $c_{\mathrm{MUF}}=2/15$ and $c'_{\mathrm{MUF}}=2/9$.
The projection therefore modifies both the
torsional complementarity and the state-dependent frame correlations without changing the ordinary Morita class.

\section{Example}\label{section:examples}

Consider $m=6$ and $k=4$, so that
$K=\{0,3\}\subset\Z_6$ and $B=\Z_6/2\Z_6$.
The pairing $e(3,[1])=-1$ identifies the
distinguished operators in \eqref{iso} with the Pauli matrices $\sigma_x$ and $\sigma_z$. The corresponding MUB follow from \eqref{mub}, with overlap $1/2$. In reduced cyclic coordinates, $0,3\in K$ correspond to $0,1\in\Z_2$, respectively. For the normalized state $\ket\Omega=(2\ket0+\ket1)/\sqrt5$, the construction of \cite{MUF} gives
\begin{align}
 M&=\frac1{\sqrt5}
 \begin{pmatrix}2&1\\1&2\end{pmatrix},
 \quad
 \Gamma=\begin{pmatrix}1&4/5\\4/5&1\end{pmatrix},
 \notag\\
 N&=\frac1{\sqrt{10}}
 \begin{pmatrix}2-i&-1+2i\\-1+2i&2-i\end{pmatrix},
 \quad c_{\mathrm{MUF}}=\frac9{50}.
\end{align}
Thus, the translation correlators determine a nonorthogonal MUF pair, whose overlap differs from that of the distinguished MUB. The pure state
$\rho_*=(I+(\sigma_x+\sigma_y+\sigma_z)/\sqrt3)/2$
also satisfies the SIC condition, with nontrivial Weyl correlators of squared modulus $1/3$. Its complex amplitudes are consistent with the reality obstruction \eqref{sic-obstruction}.

\noindent
Now, in order to see the effects of holonomies, let $u$ generate the original torsion group $T$.
Using the linking pairing, the level-restricted
characters satisfy
\begin{align}
 \operatorname{Hol}_j(u)
 &=\exp\left(\frac{2\pi i j}{d}\right),
 \qquad j\in\Z_d,
 \notag\\
 \operatorname{Hol}_j(u)^m
 &=\operatorname{Hol}_j(u)^k=1.
\end{align}
For a subgroup of order $\ell$, the projection
\eqref{torsion-projection} identifies labels
differing by $d'=d/\ell$. Consequently, the
phase observable $\operatorname{Hol}_j(u)$
is replaced by its invariant power
\begin{align}
 \overline{\operatorname{Hol}}_{[j]}(u)
 &=\operatorname{Hol}_j(u)^\ell=\exp\left(\frac{2\pi i j}{d'}\right).
 \label{projected-holonomy}
\end{align}
For example, taking $m=12$, $k=6$ and
$L_0=\{0,3\}$ in reduced cyclic coordinates,
the surviving character values are the cube
roots of unity rather than the sixth roots.
The parameters $m$ and $k$ remain unchanged,
while the effective representation has dimension
$d'=3$. Accordingly, the projected MUB overlap
becomes $1/3$ and the parity obstruction to
real SIC fiducials is removed.

\noindent
This reduction preserves ordinary Morita equivalence
by \eqref{corner}, but changes the finite extension
reconstructed in \eqref{tannaka} and the quantum
overlaps in \eqref{projected-mub} and
\eqref{reducedmuf}.\footnote{More generally,
$\Z_4$ and $\Z_2^2$ yield the same matrix algebra
$M_4(\C)$ but finite Heisenberg extensions of
orders $64$ and $32$, respectively. Their
representation categories are not categorically
Morita equivalent, since their Drinfeld centers
have different dimensions
\cite{EGNO}, \cite{ENO}, \cite{Apruzzi:2023uma}.}

\noindent
Finally, suppose that the reduced algebra admits
a unital $*$-representation
$\pi:A\to\mathcal B(\mathcal H)$ on a physical
Hilbert space. With
$\mathcal H_0=\pi(E_{00})\mathcal H$, the map
\begin{align}
 \mathcal U:\mathcal K\otimes\mathcal H_0
 &\longrightarrow\mathcal H,
 \notag\\
 \ket i\otimes\xi
 &\longmapsto\pi(E_{i0})\xi
\end{align}
is unitary by the matrix-unit relations.
Consequently,
\begin{align}
 \mathcal U^{-1}\pi(a)\mathcal U&=a\otimes I_{\mathcal H_0},
 \notag\\
 \mathcal U^{-1}\pi(A)'\mathcal U
 &=I_{\mathcal K}\otimes\mathcal B(\mathcal H_0).
 \label{physical-commutant}
\end{align}
This extends the finite-dimensional decomposition
of Section~\ref{section: Explicit Morita equivalence}. If the physical evolution commutes
with $\pi(A)$, its Hamiltonian takes the form
$\mathcal U^{-1}H_{\mathrm{M2}}\mathcal U
=I_{\mathcal K}\otimes H_{\mathrm{mult}}$.
Hence, every eigenvalue with finite multiplicity
has multiplicity divisible by $\gcd(m,k)$.
This provides a sufficient criterion for
torsion-induced spectral multiplicities.
Its physical realization within M2-branes
with fluxes and parabolic target-space monodromy
\cite{https://doi.org/10.1002/prop.70061}
requires compatibility with the membrane
constraints and Ward identities.

\section{Conclusions}

\noindent
The generalized symmetry structure of compactified
M2-branes, together with the $k$ level restriction associated to the coupling of the inflow term that induces torsion on the background field $\mathcal B^r$, and the torsion associated with the
parabolic monodromy of the M2-brane worldvolume $m$, motivates a finite torsional
model whose dimension is determined by $d=\gcd(m,k)$.
The finite cup-product pairing between the level-restricted torsional sector and its dual fixes its exchange
phases and determines a marked Weyl--Heisenberg
$*$-algebra. Motivated by the M2-brane winding and monopole operators, we construct the torsional translation and character operators, which are identified through \eqref{iso} with the shift and clock operators of the MUF
formalism \cite{MUF}. This correspondence preserves
states, ordered correlators and frame spectra,
providing an exact identification between the two
reduced algebraic constructions.

\noindent
The arithmetic of the surviving torsion constrains
the quantum complementarity of the representation.
In particular, for $d>1$, \eqref{polbound} establishes that
a complete set of cyclic Weyl MUB exists precisely
when $\gcd(m,k)$ is prime, while
\eqref{sic-obstruction} excludes real SIC fiducials
in the distinguished torsional basis when
$\gcd(m,k)$ is even. Furthermore, the Gram matrices
of translation-generated frames are determined
by torsional correlators, with their MUF overlap
depending on the spectral probabilities of the
chosen state. Thus, the monodromy and the discrete
level determine the available cyclic Weyl
polarizations, whereas the state determines
the corresponding frame correlations. Observe that in order to establish the Morita equivalence with the quantum information basis is necessary that $d>1$ and that the torsion of the flat gerbe associated to the inflow term coupling in the M2-brane and the worldvolume monodromy, both, must be nontrivial.

\noindent
The explicit Morita context separates the
information retained by the module categories
from that encoded by the marked operators.
Although $\Pic(A)$ is trivial, the tensor category
of the finite Heisenberg extension retains
$d^2$ invertible objects, together with fusion
rules and irreducible sectors controlled by the
arithmetic of the torsion. In particular, the
parity dependence of \eqref{self-fusion} and the
SIC obstruction originate from the same
order-two torsion structure.
Tannakian reconstruction recovers the finite
central extension, allowing the MUB overlap
to be expressed through the categorical
invariants in \eqref{categorical-mub}.

\noindent
Under finite subgroup projection, the invariant
holonomy observables distinguish fewer torsional
classes without requiring a change in $m$ or $k$.
The resulting reduction $d'=d/|L_0|$ modifies
the complementary overlaps, the finite Heisenberg
extension and the arithmetic obstruction to
real SIC fiducials, while preserving ordinary
Morita equivalence. Hence, the marked and tensor
structures distinguish reductions that are
invisible at the level of ordinary module
categories.

\noindent
Finally, a unital $*$-representation of the
finite algebra on the physical Hilbert space
induces a torsional tensor factor. If the
physical evolution commutes
with its action, the Hamiltonian
acts only on the multiplicity space, implying
that every finite spectral multiplicity is
divisible by $\gcd(m,k)$. This provides a
sufficient criterion for relating the membrane
torsion to spectral degeneracies. The realization of the Weyl algebra must still be checked against the membrane constraints.

\noindent
 It would be interesting to extend this work to the perspective of a Wess-Zumino term and determine how the basis of observables becomes modified. Also, another interesting  generalization would be to realize this equivalence in the case when the compactified M2-branes with generalized symmetries include monodromy associated to compact sectors of the target space and fluxes \cite{twisted}. We leave this for future work.
%%%%%%%%%%%%%%%%%%%%%%%%%%%%%%%%%%%%%%%%%%
% MDPI declarations: complete and confirm these before submission.
% \authorcontributions{...}
% \funding{...}
% \institutionalreview{...}
% \informedconsent{...}
% \dataavailability{...}

\acknowledgments{FCP is supported by Doctorado nacional (ANID) 2023 Scholarship N$21230379$, project MATH-AMSUD 240048, and supported as graduate student in the “Doctorado en Física Mención Física-Matemática” Ph.D. program at the Universidad de Antofagasta.  MPGM has been  partially supported by the PID2024-155685NB-C21 MCI Spanish Grants and by the University of La Rioja project REGI2025/41. AR would like to thank MATH-AMSUD 240048  project and the Scientific Research Computing Institute of the University of La Rioja (SCRIUR), Spain.}

% \conflictsofinterest{...}

%%%%%%%%%%%%%%%%%%%%%%%%%%%%%%%%%%%%%%%%%%
\reftitle{References}
% The MDPI class selects the bibliography style for the chosen journal.
\bibliography{biblio}

\begin{thebibliography}{999}

\bibitem[Gaiotto et~al.(2015)Gaiotto, Kapustin, Seiberg, and Willett]{GKSW}
Gaiotto, D.; Kapustin, A.; Seiberg, N.; Willett, B.
\newblock Generalized global symmetries.
\newblock {\em JHEP} {\bf 2015}, {\em 02},~172,
  \href{http://arxiv.org/abs/1412.5148}{{\normalfont [1412.5148]}}.

\bibitem[Schafer-Nameki(2024)]{Schafer-Nameki:2023jdn}
Schafer-Nameki, S.
\newblock {ICTP lectures on (non-)invertible generalized symmetries}.
\newblock {\em Phys. Rept.} {\bf 2024}, {\em 1063},~1--55,
  \href{http://arxiv.org/abs/2305.18296}{{\normalfont
  [arXiv:hep-th/2305.18296]}}.
\newblock {\url{https://doi.org/10.1016/j.physrep.2024.01.007}}.

\bibitem[Caro-P\'{e}rez et~al.(2026)Caro-P\'{e}rez, Garc\'{i}a~del Moral, and
  Restuccia]{M2}
Caro-P\'{e}rez, F.; Garc\'{i}a~del Moral, M.P.; Restuccia, A.
\newblock {M2}-branes, Higher Form Symmetries and {1-Gerbes}.
\newblock arXiv:2602.16582v2,  2026,
  \href{http://arxiv.org/abs/2602.16582v2}{{\normalfont [2602.16582v2]}}.

\bibitem[Schwinger(1960)]{Schwinger}
Schwinger, J.
\newblock Unitary operator bases.
\newblock {\em Proc. Natl. Acad. Sci. USA} {\bf 1960}, {\em 46},~570.

\bibitem[Wootters and Fields(1989)]{WF}
Wootters, W.K.; Fields, B.D.
\newblock Optimal state-determination by mutually unbiased measurements.
\newblock {\em Ann. Phys.} {\bf 1989}, {\em 191},~363--381.

\bibitem[Caro~P\'{e}rez et~al.(2022)Caro~P\'{e}rez, Gonz\'{a}lez~Avella, and
  Goyeneche]{MUF}
Caro~P\'{e}rez, F.; Gonz\'{a}lez~Avella, V.; Goyeneche, D.
\newblock Mutually unbiased frames.
\newblock {\em Quantum} {\bf 2022}, {\em 6},~851.
\newblock {\url{https://doi.org/10.22331/q-2022-11-03-851}}.

\bibitem[Freed et~al.(2007)Freed, Moore, and Segal]{FMS}
Freed, D.S.; Moore, G.W.; Segal, G.
\newblock Heisenberg groups and noncommutative fluxes.
\newblock {\em Ann. Phys.} {\bf 2007}, {\em 322},~236--285,
  \href{http://arxiv.org/abs/hep-th/0605200}{{\normalfont [hep-th/0605200]}}.

\bibitem[McNulty and Weigert(2026)]{McNulty:2024ggu}
McNulty, D.; Weigert, S.
\newblock {Mutually Unbiased Bases in Composite Dimensions {\textendash} A
  Review}.
\newblock {\em Quantum} {\bf 2026}, {\em 10},~2051,
  \href{http://arxiv.org/abs/2410.23997}{{\normalfont
  [arXiv:quant-ph/2410.23997]}}.
\newblock {\url{https://doi.org/10.22331/q-2026-04-01-2051}}.

\bibitem[Freed et~al.(2007)Freed, Moore, and Segal]{FMSunc}
Freed, D.S.; Moore, G.W.; Segal, G.
\newblock The uncertainty of fluxes.
\newblock {\em Commun. Math. Phys.} {\bf 2007}, {\em 271},~247--274.
\newblock {\url{https://doi.org/10.1007/s00220-006-0181-3}}.

\bibitem[Apruzzi et~al.(2023)Apruzzi, Bonetti, Garc{\'\i}a~Etxebarria,
  Hosseini, and Schafer-Nameki]{Apruzzi:2021nmk}
Apruzzi, F.; Bonetti, F.; Garc{\'\i}a~Etxebarria, I.; Hosseini, S.S.;
  Schafer-Nameki, S.
\newblock {Symmetry TFTs from String Theory}.
\newblock {\em Commun. Math. Phys.} {\bf 2023}, {\em 402},~895--949,
  \href{http://arxiv.org/abs/2112.02092}{{\normalfont
  [arXiv:hep-th/2112.02092]}}.
\newblock {\url{https://doi.org/10.1007/s00220-023-04737-2}}.

\bibitem[Lam(1999)]{Morita}
Lam, T.Y.
\newblock {\em Lectures on Modules and Rings}; Springer,  1999.
\newblock Ch. 7.

\bibitem[Etingof et~al.(2015)Etingof, Gelaki, Nikshych, and Ostrik]{EGNO}
Etingof, P.; Gelaki, S.; Nikshych, D.; Ostrik, V.
\newblock {\em Tensor Categories}; AMS,  2015.

\bibitem[Deligne and Milne(1982)]{DM}
Deligne, P.; Milne, J.S.
\newblock Tannakian categories. In {\em Hodge Cycles, Motives, and Shimura
  Varieties}; Springer,  1982; Vol. 900, {\em Lecture Notes in Mathematics},
  pp. 101--228.

\bibitem[Hatcher(2002)]{Hatcher}
Hatcher, A.
\newblock {\em Algebraic Topology}; Cambridge University Press,  2002.

\bibitem[Massuyeau(2011)]{Mass}
Massuyeau, G.
\newblock An introduction to the abelian {Reidemeister} torsion of
  three-dimensional manifolds.
\newblock {\em Ann. Math. Blaise Pascal} {\bf 2011}, {\em 18},~61--140.
\newblock Sec. 6.2.

\bibitem[Quillen(1996)]{Quillen1996}
Quillen, D.
\newblock {$K_0$} for nonunital rings and {M}orita invariance.
\newblock {\em Journal f{\"u}r die reine und angewandte Mathematik} {\bf 1996},
  {\em 1996},~197--217.
\newblock {\url{https://doi.org/10.1515/crll.1996.472.197}}.

\bibitem[Singal et~al.(2023)Singal, Chiang, Hsu, Kim, Goan, and
  Hsieh]{Singal:2022dqu}
Singal, T.; Chiang, C.; Hsu, E.; Kim, E.; Goan, H.S.; Hsieh, M.H.
\newblock {Counting stabiliser codes for arbitrary dimension}.
\newblock {\em Quantum} {\bf 2023}, {\em 7},~1048,
  \href{http://arxiv.org/abs/2209.01449}{{\normalfont
  [arXiv:quant-ph/2209.01449]}}.
\newblock {\url{https://doi.org/10.22331/q-2023-07-06-1048}}.

\bibitem[Appleby(2005)]{Appleby}
Appleby, D.M.
\newblock Symmetric informationally complete--positive operator valued measures
  and the extended {Clifford} group.
\newblock {\em J. Math. Phys.} {\bf 2005}, {\em 46},~052107,
  \href{http://arxiv.org/abs/quant-ph/0412001}{{\normalfont
  [quant-ph/0412001]}}.

\bibitem[Rastegin(2013)]{Rastegin:2013yld}
Rastegin, A.E.
\newblock {Uncertainty relations for MUBs and SIC-POVMs in terms of generalized
  entropies}.
\newblock {\em Eur. Phys. J. D} {\bf 2013}, {\em 67},~269,
  \href{http://arxiv.org/abs/1303.4467}{{\normalfont
  [arXiv:quant-ph/1303.4467]}}.
\newblock {\url{https://doi.org/10.1140/epjd/e2013-40453-2}}.

\bibitem[Etingof et~al.(2010)Etingof, Nikshych, and Ostrik]{ENO}
Etingof, P.; Nikshych, D.; Ostrik, V.
\newblock Fusion categories and homotopy theory.
\newblock {\em Quantum Topol.} {\bf 2010}, {\em 1},~209--273.
\newblock {\url{https://doi.org/10.4171/qt/6}}.

\bibitem[Apruzzi et~al.(2024)Apruzzi, Bonetti, Gould, and
  Schafer-Nameki]{Apruzzi:2023uma}
Apruzzi, F.; Bonetti, F.; Gould, D.S.W.; Schafer-Nameki, S.
\newblock {Aspects of categorical symmetries from branes: SymTFTs and
  generalized charges}.
\newblock {\em SciPost Phys.} {\bf 2024}, {\em 17},~025,
  \href{http://arxiv.org/abs/2306.16405}{{\normalfont
  [arXiv:hep-th/2306.16405]}}.
\newblock {\url{https://doi.org/10.21468/SciPostPhys.17.1.025}}.

\bibitem[Moral et~al.(2026)Moral, Heras, and
  Restuccia]{https://doi.org/10.1002/prop.70061}
Moral, M.P.G.d.; Heras, C.l.; Restuccia, A.
\newblock Torsion in M2-Brane Theory.
\newblock {\em Fortschritte der Physik} {\bf 2026}, {\em 74},~e70061,
  \href{http://arxiv.org/abs/https://onlinelibrary.wiley.com/doi/pdf/10.1002/prop.70061}{{\normalfont
  [https://onlinelibrary.wiley.com/doi/pdf/10.1002/prop.70061]}}.
\newblock {\url{https://doi.org/https://doi.org/10.1002/prop.70061}}.

\bibitem[Garc\'{i}a~del Moral et~al.(2020)]{twisted}
Garc\'{i}a~del Moral, M.P.;  et~al.
\newblock Fluxes, twisted tori, monodromy and {$U(1)$} supermembranes.
\newblock {\em JHEP} {\bf 2020}, {\em 09},~097.

\end{thebibliography}

\end{document}